\documentclass[preprint,12pt,times,onecolumn]{elsarticle}
\usepackage[utf8]{inputenc}
\usepackage[T1]{fontenc}
\usepackage{amsthm,amsfonts,amssymb}
\usepackage[fleqn]{amsmath}
\usepackage{mathtools}
\usepackage{txfonts}
\usepackage{graphicx}
\usepackage{geometry} 
\usepackage{lineno}
\usepackage[hidelinks]{hyperref}
\modulolinenumbers[1]
\newcommand{\Tr}{\operatorname{Tr}}
\newcommand{\spins}{\{\sigma\}}
\newcommand{\ve}{\varepsilon}
\hypersetup{pdftitle={A q-deformed Hamiltonian for the one-dimensional Ising model},pdfauthor={Ignacio S. Gomez and Ian de Jesus Fontenele Lopes}}

\begin{document}
\begin{frontmatter}

\title{A $q$-deformed Hamiltonian for the one-dimensional Ising model}

\author[itapetinga,profisica]{Ignacio S. Gomez\corref{cor1}}
\ead{ignacio.gomez@uesb.edu.br}
\author[profisica]{Ian de Jesus Fontenele Lopes}
\ead{ijflopes.profisica@uesc.br}
\cortext[cor1]{Corresponding author}
\address[itapetinga]{Departamento de Ci\^encias Exatas e Naturais, Universidade Estadual do Sudoeste da Bahia, BR 415, Itapetinga, BA, 45700-000, Brazil}
\address[profisica]{PROF\'ISICA -- Programa de P\'os-Gradua\c{c}\~ao em F\'isica, Universidade Estadual de Santa Cruz, 45650-000 Ilh\'eus, BA, Brazil}

\begin{abstract}
We propose a deformation of the one-dimensional Ising Hamiltonian based on the $q$-sum associated with the algebra of nonextensive statistical mechanics. By introducing a fixed energy scale, the deformation acts directly on dimensional local energies and yields a temperature-independent, nonadditive Hamiltonian. Its product representation induces effective couplings between bonds at arbitrary separations, including many-spin contributions. In contrast to formulations based on generalized statistical weights, we retain the ordinary canonical Boltzmann factor. For a finite periodic chain in an arbitrary uniform magnetic field, expansion of this factor gives an absolutely convergent series of traces of $2\times2$ transfer matrices. At zero field, the binomial structure of the corresponding eigenvalues allows the series to be resummed exactly into a finite sum over even numbers of domain walls, with explicit combinatorial multiplicities. For $N$ spins, this reduces the sum over $2^N$ configurations to $\lfloor N/2\rfloor+1$ sectors. The conventional Ising partition function is recovered in the limit $q\to1$ at fixed $N$. These results establish a finite-size analytical framework for subsequent investigations of magnetic observables, nonextensivity and thermodynamic scaling.
\end{abstract}

\begin{keyword}
Ising model \sep $q$-algebra \sep Nonadditive Hamiltonian \sep Transfer matrix \sep Partition function \sep Domain walls
\end{keyword}
\end{frontmatter}

\section{Introduction}

The Ising model is a paradigmatic framework for investigating the relationship between microscopic interactions and collective phenomena in statistical mechanics \cite{Ising1925,Yeomans1992,Baxter1982}. In one dimension, the conventional model with nearest-neighbor interactions admits an exact solution through the transfer-matrix method. Its simplicity provides a useful reference for examining how modifications of the microscopic Hamiltonian affect equilibrium statistical properties. In particular, the ferromagnetic chain with finite-range nearest-neighbor coupling does not exhibit spontaneous magnetic ordering at positive temperature in the thermodynamic limit.

Generalizations of statistical mechanics motivated by nonadditivity and nonextensivity have provided alternative approaches to interacting systems \cite{Tsallis1988,Tsallis2009}. The Ising chain has been studied within generalized statistics by Andrade \cite{Andrade1991,Andrade1994}, while transfer-matrix methods have also been employed to investigate scaling properties of Ising chains with long-range interactions \cite{AndradePinho2005}. A complementary line of development concerns the algebraic operations associated with generalized logarithms and exponentials. In particular, Borges introduced a deformed algebra whose addition rule, the $q$-sum, is compatible with the composition of $q$-logarithms \cite{Borges2004}.

In the present work, we use this algebraic operation to define a modification of the microscopic energy of a one-dimensional Ising chain. The deformation is introduced at the level of the Hamiltonian, rather than by replacing the ordinary Boltzmann factor with a generalized exponential. A fixed energy scale is employed to ensure dimensional consistency and to avoid introducing an explicit temperature dependence into the Hamiltonian. Although the elementary energies are defined on nearest-neighbor bonds, their nonadditive composition produces effective interactions extending beyond the original local structure.

The aim of this work is to establish the model and derive exact analytical representations of its canonical partition function for finite chains. We first introduce the conventional model and the relevant algebraic operation. We then construct the deformed Hamiltonian and examine its basic properties. Next, we derive a family of transfer matrices for an arbitrary uniform magnetic field and obtain the corresponding spectral representation. At zero field, we eliminate the infinite series by an exact resummation and interpret the resulting coefficients in terms of domain-wall configurations. The thermodynamic and magnetic consequences of the deformation are left for subsequent investigation.

\section{Preliminaries}
\subsection{The conventional Ising chain}

Consider a one-dimensional lattice with $N\geq2$ labeled sites and spin variables $\sigma_i\in\{-1,+1\}$. Periodic boundary conditions are imposed, $\sigma_{N+1}=\sigma_1$. The conventional Hamiltonian in a uniform external magnetic field is
\begin{equation}
H(\sigma)=-J\sum_{i=1}^{N}\sigma_i\sigma_{i+1}
-h\sum_{i=1}^{N}\sigma_i,
\label{eq:ising}
\end{equation}
where $J$ is the coupling constant and $h$ is the field parameter in energy units. The ferromagnetic case corresponds to $J>0$. All sums refer to the $N$ bonds of the periodic chain. In what follows, we adopt the symmetric local-energy decomposition
\begin{equation}
\ve_i=-J\sigma_i\sigma_{i+1}-\frac{h}{2}(\sigma_i+\sigma_{i+1}),\qquad
H(\sigma)=\sum_{i=1}^{N}\ve_i.
\label{eq:local}
\end{equation}
The second equality follows from periodicity, which ensures that the field contribution of each spin is counted once.

In the canonical ensemble at inverse temperature $\beta=1/(k_BT)$, with $T>0$, the partition function of the conventional chain is
\begin{equation}
Z_0=\sum_{\spins}e^{-\beta H(\sigma)}
=\sum_{\spins}\prod_{i=1}^{N}e^{-\beta\ve_i},
\label{eq:ordinaryZ}
\end{equation}
where the subscript $0$ denotes the absence of the deformation introduced below. The factorization in Eq.~\eqref{eq:ordinaryZ} leads to the ordinary transfer matrix, written in the ordered basis $(+1,-1)$ as
\begin{equation}
T^{(0)}=\begin{pmatrix}
e^{\beta(J+h)}&e^{-\beta J}\\
e^{-\beta J}&e^{\beta(J-h)}
\end{pmatrix}.
\label{eq:ordinaryT}
\end{equation}
By periodicity, $Z_0=\Tr[(T^{(0)})^N]$. The eigenvalues of $T^{(0)}$ are
\begin{equation}
\Lambda_\pm=e^{\beta J}\cosh(\beta h)
\pm\sqrt{e^{2\beta J}\sinh^2(\beta h)+e^{-2\beta J}},
\label{eq:ordinaryeig}
\end{equation}
so that $Z_0=\Lambda_+^N+\Lambda_-^N$ \cite{Yeomans1992,Baxter1982}. This provides the reference expression for the undeformed limit of the proposed model.

\subsection{The \texorpdfstring{$q$}{q}-sum and dimensional energies}

The $q$-algebra associated with nonextensive statistical mechanics includes the generalized addition rule \cite{Borges2004}
\begin{equation}
x\oplus_q y=x+y+(1-q)xy,
\label{eq:qsum}
\end{equation}
where $q\in\mathbb{R}$ is dimensionless and the ordinary addition is recovered for $q=1$. This operation is commutative and associative. Its algebraic compatibility with the generalized logarithm $\ln_q x=(x^{1-q}-1)/(1-q)$, for $x>0$ and $q\neq1$, is expressed by
\begin{equation}
\ln_q(xy)=\ln_q(x)\oplus_q\ln_q(y).
\end{equation}

To apply Eq.~\eqref{eq:qsum} to quantities with dimensions of energy, we introduce a fixed positive energy scale $E_*$, independent of temperature and system size, and define
\begin{equation}
\gamma=\frac{1-q}{E_*},\qquad [\gamma]=[\mathrm{energy}]^{-1}.
\label{eq:gamma}
\end{equation}
For two dimensional energies $u$ and $v$, we use the operation
\begin{equation}
\boxed{u\oplus_\gamma v=u+v+\gamma uv.}
\label{eq:dsum}
\end{equation}
Equivalently, $u\oplus_\gamma v=E_*[(u/E_*)\oplus_q(v/E_*)]$. In this way, all terms in Eq.~\eqref{eq:dsum} have the same dimensions. The commutativity and associativity of the original $q$-sum are preserved; for instance, both $(u\oplus_\gamma v)\oplus_\gamma w$ and $u\oplus_\gamma(v\oplus_\gamma w)$ are equal to $u+v+w+\gamma(uv+uw+vw)+\gamma^2uvw$. The neutral element is zero, and the undeformed operation is recovered as $\gamma\to0$. Here $q$ parametrizes the composition of microscopic energies; it is not introduced as an entropic index in the canonical probability distribution.

\section{Proposed \texorpdfstring{$q$}{q}-deformed Hamiltonian}

\subsection{Construction and basic properties}

We define the energy of a spin configuration by replacing the ordinary sum in Eq.~\eqref{eq:local} with the successive deformed sum
\begin{equation}
H_\gamma(\sigma)=\ve_1\oplus_\gamma\ve_2\oplus_\gamma\cdots\oplus_\gamma\ve_N.
\label{eq:defH}
\end{equation}
The choice of local energies in Eq.~\eqref{eq:local} is part of the definition of this model. Different decompositions that yield the same conventional Hamiltonian need not yield the same deformed Hamiltonian. For the same reason, shifting individual local energy references before applying the deformation is not generally equivalent to an overall configuration-independent energy shift.

An explicit expression for Eq.~\eqref{eq:defH} follows from the identity
\begin{equation}
1+\gamma(u\oplus_\gamma v)=(1+\gamma u)(1+\gamma v),
\label{eq:identity}
\end{equation}
which is obtained directly from Eq.~\eqref{eq:dsum}. Let $S_j=\ve_1\oplus_\gamma\cdots\oplus_\gamma\ve_j$. Since $S_1=\ve_1$, successive application of Eq.~\eqref{eq:identity} gives
\begin{equation}
1+\gamma S_j=(1+\gamma S_{j-1})(1+\gamma\ve_j)
=\prod_{i=1}^{j}(1+\gamma\ve_i).
\end{equation}
The last equality follows by induction. Taking $j=N$ and solving for $H_\gamma$, we obtain
\begin{equation}
\boxed{H_\gamma(\sigma)=\frac{1}{\gamma}\left[\prod_{i=1}^{N}(1+\gamma\ve_i)-1\right],\qquad \gamma\neq0.}
\label{eq:mainH}
\end{equation}
In terms of the original deformation parameter, this result takes the form
\begin{equation}
H_\gamma(\sigma)=\frac{E_*}{1-q}\left[\prod_{i=1}^{N}\left(1+\frac{1-q}{E_*}\ve_i\right)-1\right].
\end{equation}
Unlike a deformation applied to dimensionless quantities $-\beta\ve_i$, Eq.~\eqref{eq:mainH} is defined without reference to the temperature. In particular, $(\partial H_\gamma/\partial\beta)_{J,h,\gamma}=0$.

\subsection{Nonadditivity and induced interactions}

The product form makes the nonadditivity of the energy explicit. For two disjoint sets of bonds $A$ and $B$, define $H_\gamma(A)$ and $H_\gamma(B)$ by the same deformed composition restricted to those sets. Equation~\eqref{eq:identity} implies
\begin{equation}
H_\gamma(A\cup B)=H_\gamma(A)+H_\gamma(B)+\gamma H_\gamma(A)H_\gamma(B).
\label{eq:nonadd}
\end{equation}
This is an algebraic statement about the composition of bond energies, not a statement that independently prepared physical subsystems necessarily interact in the same manner.

Expansion of the product in Eq.~\eqref{eq:mainH} gives the finite polynomial
\begin{align}
H_\gamma(\sigma)={}&\sum_i\ve_i+\gamma\sum_{i<j}\ve_i\ve_j
+\gamma^2\sum_{i<j<k}\ve_i\ve_j\ve_k+\cdots\notag\\
&+\gamma^{N-1}\prod_{i=1}^{N}\ve_i.
\label{eq:expH}
\end{align}
The first contribution is the conventional Hamiltonian. The higher-order terms couple sets of bonds, including spatially separated bonds, and generally generate effective many-spin interactions. For example, at zero field, the first-order term associated with two disjoint bonds is $\gamma J^2\sigma_i\sigma_{i+1}\sigma_j\sigma_{j+1}$. Products of bonds that share sites may reduce to lower-order spin interactions because $\sigma_i^2=1$. Thus, although the elementary energies are local, the deformed Hamiltonian cannot in general be classified as a conventional nearest-neighbor Hamiltonian.

For fixed finite $N$, Eq.~\eqref{eq:expH} also shows that the apparent singularity in Eq.~\eqref{eq:mainH} at $\gamma=0$ is removable. In particular,
\begin{equation}
\lim_{\gamma\to0}H_\gamma(\sigma)=\sum_{i=1}^{N}\ve_i=H(\sigma).
\label{eq:limitH}
\end{equation}
Nonadditivity follows from the composition law, whereas extensivity concerns the scaling with $N$. The latter is not assumed in this construction and must be analyzed separately.

\section{Exact transfer-matrix representation}

\subsection{Canonical partition function and exponential expansion}

Once the deformed Hamiltonian has been specified, we introduce the ordinary canonical probability distribution
\begin{equation}
p_\gamma(\sigma)=\frac{e^{-\beta H_\gamma(\sigma)}}{Z_\gamma},\qquad
Z_\gamma=\sum_{\spins}e^{-\beta H_\gamma(\sigma)}.
\label{eq:canonical}
\end{equation}
The statistical weights are ordinary exponentials, and no $q$-exponential or generalized normalization is required. For finite $N$ and finite real microscopic parameters, $H_\gamma$ is real and finite, and all canonical weights are strictly positive. In particular, the algebraic results below do not require a cutoff on the sign of the factors $1+\gamma\ve_i$.

Substituting Eq.~\eqref{eq:mainH} into Eq.~\eqref{eq:canonical}, we obtain
\begin{equation}
Z_\gamma=e^{\beta/\gamma}\sum_{\spins}
\exp\left[-\frac{\beta}{\gamma}\prod_{i=1}^{N}(1+\gamma\ve_i)\right].
\label{eq:Zprod}
\end{equation}
Unlike Eq.~\eqref{eq:ordinaryZ}, the exponential in Eq.~\eqref{eq:Zprod} does not factorize directly into a product of bond-dependent weights. Nevertheless, using the Taylor series of the ordinary exponential, one finds
\begin{align}
Z_\gamma={}&e^{\beta/\gamma}\sum_{\spins}\sum_{m=0}^{\infty}
\frac{(-\beta/\gamma)^m}{m!}\left[\prod_{i=1}^{N}(1+\gamma\ve_i)\right]^m\notag\\
={}&e^{\beta/\gamma}\sum_{m=0}^{\infty}\frac{(-\beta/\gamma)^m}{m!}
\sum_{\spins}\prod_{i=1}^{N}(1+\gamma\ve_i)^m.
\label{eq:Zexpansion}
\end{align}
For finite $N$, the interchange of the sums is justified by absolute convergence. Indeed, if $R(\sigma)=\prod_i(1+\gamma\ve_i)$, then
\begin{equation}
\sum_{\spins}\sum_{m=0}^{\infty}\frac{|\beta R(\sigma)/\gamma|^m}{m!}
=\sum_{\spins}e^{|\beta R(\sigma)/\gamma|}<\infty.
\label{eq:convergence}
\end{equation}
Each fixed order $m$ of the expansion thus recovers a product of local factors. This observation is the basis of the transfer-matrix construction.

\subsection{Family of transfer matrices}

For each nonnegative integer $m$, define a $2\times2$ matrix $T_m$ by
\begin{align}
(T_m)_{\sigma,\sigma'}
&=[1+\gamma\ve(\sigma,\sigma')]^m\notag\\
&=\left[1-\gamma J\sigma\sigma'-\frac{\gamma h}{2}(\sigma+\sigma')\right]^m.
\label{eq:Tm_element}
\end{align}
For $m=0$, every entry is defined as unity, including when a base vanishes, as required by the zeroth-order Taylor coefficient. Evaluating the four entries in the basis $(+1,-1)$, we find
\begin{equation}
\boxed{T_m=\begin{pmatrix}
[1-\gamma(J+h)]^m & (1+\gamma J)^m\\
(1+\gamma J)^m & [1-\gamma(J-h)]^m
\end{pmatrix}.}
\label{eq:Tm}
\end{equation}
At a fixed order $m$, the sum over all spin configurations may be written as
\begin{align}
\sum_{\spins}\prod_{i=1}^{N}(T_m)_{\sigma_i,\sigma_{i+1}}
&=\sum_{\sigma_1,\ldots,\sigma_N}(T_m)_{\sigma_1,\sigma_2}\cdots(T_m)_{\sigma_N,\sigma_1}\notag\\
&=\sum_{\sigma_1=\pm1}(T_m^N)_{\sigma_1,\sigma_1}
=\Tr(T_m^N),
\label{eq:trace}
\end{align}
where the last factor in the first line implements the periodic boundary condition. Inserting Eq.~\eqref{eq:trace} into Eq.~\eqref{eq:Zexpansion} gives
\begin{equation}
\boxed{Z_\gamma=e^{\beta/\gamma}\sum_{m=0}^{\infty}
\frac{(-\beta/\gamma)^m}{m!}\Tr(T_m^N),\qquad\gamma\neq0.}
\label{eq:mainseries}
\end{equation}
Equation~\eqref{eq:mainseries} is an exact representation of the partition function for a finite periodic chain in an arbitrary uniform magnetic field. In contrast with the conventional solution, it involves a family of matrices rather than a single transfer matrix. The individual $T_m$ are auxiliary matrices in an expansion, not independent statistical ensembles. In particular, their entries and the series coefficients need not separately define positive statistical weights. Positivity is a property of the full canonical expression in Eq.~\eqref{eq:canonical}.

\subsection{Spectral representation}

For convenience, write
\begin{equation}
 a_m=[1-\gamma(J+h)]^m,\quad b_m=(1+\gamma J)^m,\quad c_m=[1-\gamma(J-h)]^m.
\end{equation}
The characteristic polynomial of $T_m$ is
\begin{equation}
\det(T_m-\lambda I)=\lambda^2-(a_m+c_m)\lambda+a_mc_m-b_m^2.
\end{equation}
It follows that the two eigenvalues are
\begin{equation}
\lambda_{m,\pm}=\frac{a_m+c_m\pm\sqrt{(a_m-c_m)^2+4b_m^2}}{2}.
\label{eq:eigs}
\end{equation}
Since $T_m$ is real and symmetric, it is orthogonally diagonalizable. Invariance of the trace under similarity transformations yields
\begin{equation}
\Tr(T_m^N)=\lambda_{m,+}^N+\lambda_{m,-}^N.
\end{equation}
Consequently, Eq.~\eqref{eq:mainseries} becomes
\begin{equation}
\boxed{Z_\gamma=e^{\beta/\gamma}\sum_{m=0}^{\infty}
\frac{(-\beta/\gamma)^m}{m!}(\lambda_{m,+}^N+\lambda_{m,-}^N).}
\label{eq:spectral}
\end{equation}
No truncation in $m$ has been introduced. In particular, the dominance of an eigenvalue at a fixed order of the expansion would not by itself justify taking the thermodynamic limit inside the full infinite series.

\section{Exact resummation at zero magnetic field}
\subsection{Binomial decomposition of the spectral sum}

For $h=0$, the diagonal entries of $T_m$ coincide. Setting
\begin{equation}
a=1-\gamma J,\qquad b=1+\gamma J,
\end{equation}
we have
\begin{equation}
T_m=\begin{pmatrix}a^m&b^m\\b^m&a^m\end{pmatrix},\qquad
\{\lambda_{m,+},\lambda_{m,-}\}=\{a^m+b^m,a^m-b^m\}.
\label{eq:zeroTm}
\end{equation}
The eigenvalues are written as an unordered pair so that the expression remains valid irrespective of the sign of $b^m$. By the binomial theorem,
\begin{align}
(a^m+b^m)^N&=\sum_{k=0}^{N}\binom Nk(a^{N-k}b^k)^m,\label{eq:binplus}\\
(a^m-b^m)^N&=\sum_{k=0}^{N}\binom Nk(-1)^k(a^{N-k}b^k)^m.
\label{eq:binminus}
\end{align}
Adding Eqs.~\eqref{eq:binplus} and \eqref{eq:binminus}, we obtain a factor $1+(-1)^k$ for each term. Odd values of $k$ cancel, whereas even values contribute twice. Hence,
\begin{equation}
\lambda_{m,+}^N+\lambda_{m,-}^N=
2\sum_{\substack{0\leq k\leq N\\k\,\mathrm{even}}}\binom Nk R_{N,k}^{\,m},
\qquad R_{N,k}=a^{N-k}b^k.
\label{eq:bintrace}
\end{equation}
The relevant point is that $R_{N,k}$ does not depend on $m$.

\subsection{Elimination of the infinite series}

Substituting Eq.~\eqref{eq:bintrace} into Eq.~\eqref{eq:spectral}, one finds
\begin{align}
Z_\gamma
&=2e^{\beta/\gamma}\sum_{m=0}^{\infty}\frac{(-\beta/\gamma)^m}{m!}
\sum_{\substack{0\leq k\leq N\\k\,\mathrm{even}}}\binom Nk R_{N,k}^{\,m}\notag\\
&=2e^{\beta/\gamma}\sum_{\substack{0\leq k\leq N\\k\,\mathrm{even}}}\binom Nk
\sum_{m=0}^{\infty}\frac{[-(\beta/\gamma)R_{N,k}]^m}{m!}.
\label{eq:interchange}
\end{align}
The interchange is exact since the sum over $k$ is finite and each exponential series is absolutely convergent. The inner sum can be recognized as
\begin{equation}
\sum_{m=0}^{\infty}\frac{[-(\beta/\gamma)R_{N,k}]^m}{m!}
=\exp[-(\beta/\gamma)R_{N,k}].
\end{equation}
Recombining the exponential factors and restoring the definitions of $a$ and $b$, we arrive at
\begin{equation}
\boxed{Z_\gamma=2\sum_{\substack{0\leq k\leq N\\k\,\mathrm{even}}}\binom Nk
\exp\left\{-\frac{\beta}{\gamma}\left[(1-\gamma J)^{N-k}(1+\gamma J)^k-1\right]\right\}.}
\label{eq:finiteZ}
\end{equation}
Equation~\eqref{eq:finiteZ} is the exact finite-sum solution at $h=0$ for $\gamma\neq0$. It involves only $\lfloor N/2\rfloor+1$ terms. All spectral contributions have been retained in the resummation, which neither assumes a small deformation nor constitutes a perturbative approximation. The finite sum is also free of cancellations between positive and negative Taylor terms; for large $N$, stable evaluation of its logarithm may nevertheless be required.

\subsection{Microscopic interpretation and independent combinatorial derivation}

The integer $k$ in Eq.~\eqref{eq:finiteZ} has a direct interpretation in terms of the microscopic configurations. In zero field, $\ve_i=-J\sigma_i\sigma_{i+1}$. Therefore, a parallel bond contributes $a=1-\gamma J$ to the product in Eq.~\eqref{eq:mainH}, whereas an antiparallel bond contributes $b=1+\gamma J$. Defining a domain wall as an antiparallel bond, the energy of a configuration with $k$ walls is
\begin{equation}
\boxed{E_{\gamma,k}=\frac{a^{N-k}b^k-1}{\gamma}.}
\label{eq:sectorE}
\end{equation}
This energy is independent of the positions of the walls. Periodicity implies
\begin{equation}
\prod_{i=1}^{N}\sigma_i\sigma_{i+1}=\prod_{i=1}^{N}\sigma_i^2=1=(-1)^k,
\label{eq:parity}
\end{equation}
so $k$ must be even. There are $\binom Nk$ ways to select the $k$ antiparallel bonds among the $N$ labeled bonds. For every such selection with even $k$, the first spin can take either value, and all remaining spins are uniquely determined by the selected bonds. The two resulting configurations are related by global spin inversion. The multiplicity of the sector is therefore
\begin{equation}
\Omega_N(k)=2\binom Nk,\qquad k\ \mathrm{even}.
\label{eq:degeneracy}
\end{equation}
Here the multiplicity refers to a sector with fixed $k$; if different sectors have equal energies their multiplicities must be combined to obtain the total degeneracy of the energy level. Summing over the sectors gives
\begin{equation}
Z_\gamma=\sum_{\substack{0\leq k\leq N\\k\,\mathrm{even}}}\Omega_N(k)e^{-\beta E_{\gamma,k}},
\label{eq:combZ}
\end{equation}
which reproduces Eq.~\eqref{eq:finiteZ} independently of the spectral derivation. The normalization of the counting follows from $\sum_{k\,\mathrm{even}}\Omega_N(k)=2^N$. This establishes the equivalence between the binomial decomposition of the transfer-matrix spectrum and the exact combinatorial description of the zero-field chain. The counting does not rely on a heuristic domain-wall free-energy argument.

\section{Recovery of the conventional model and scope of the solution}

For fixed $N$, Eq.~\eqref{eq:limitH} and the finiteness of the configuration sum imply, for any finite uniform field,
\begin{equation}
\lim_{\gamma\to0}Z_\gamma=\sum_{\spins}e^{-\beta H(\sigma)}=Z_0.
\label{eq:limitZ}
\end{equation}
In zero field, this property can be checked directly from Eq.~\eqref{eq:finiteZ}. Expanding its product for fixed $N$ and $k$ gives
\begin{equation}
(1-\gamma J)^{N-k}(1+\gamma J)^k=1-\gamma J(N-2k)+O(\gamma^2).
\end{equation}
It follows that $E_{\gamma,k}\to -NJ+2Jk$ and
\begin{equation}
Z_0=2e^{\beta NJ}\sum_{\substack{0\leq k\leq N\\k\,\mathrm{even}}}\binom Nk e^{-2\beta Jk}.
\end{equation}
Using the even part of the binomial expansion,
\begin{equation}
2\sum_{k\,\mathrm{even}}\binom Nk x^k=(1+x)^N+(1-x)^N,
\end{equation}
we finally obtain
\begin{equation}
\boxed{Z_0=[2\cosh(\beta J)]^N+[2\sinh(\beta J)]^N,}
\label{eq:limitZero}
\end{equation}
in agreement with the conventional transfer-matrix expression.

As a simple finite-size check, for $N=4$ and $h=0$, the only sectors are $k=0,2,4$, with multiplicities $2,12,2$, respectively. Equation~\eqref{eq:finiteZ} then gives
\begin{align}
Z_\gamma={}&2\exp[-\beta(a^4-1)/\gamma]
+12\exp[-\beta(a^2b^2-1)/\gamma]\notag\\
&+2\exp[-\beta(b^4-1)/\gamma].
\end{align}
The three contributions exhaust all sixteen configurations of the periodic chain. In the undeformed limit, the expression reduces to $2e^{4\beta J}+12+2e^{-4\beta J}$, consistently with Eq.~\eqref{eq:limitZero}.

The analytical results established here refer to finite chains. The exact representation at nonzero field is Eq.~\eqref{eq:spectral}, while the resummed expression in Eq.~\eqref{eq:finiteZ} is restricted to zero field. The finite-size recovery of the conventional model does not assert that the limits $\gamma\to0$ and $N\to\infty$ commute. In particular, the nonadditive composition of energy motivates a separate investigation of the size dependence of the free energy $F_{\gamma,N}=-\beta^{-1}\ln Z_\gamma$ and of other thermodynamic observables, without assuming in advance that their conventional extensive scaling is recovered.

\section{Conclusions and perspectives}

We have proposed a one-dimensional Ising model in which the microscopic Hamiltonian is constructed through a nonadditive composition of dimensional nearest-neighbor bond energies. The introduction of a fixed energy scale allows the $q$-sum to be applied consistently to these energies, without introducing temperature dependence into the Hamiltonian. The resulting product representation displays explicitly the induced couplings between bonds and recovers the conventional Hamiltonian as $q\to1$ for finite $N$.

By retaining the ordinary canonical Boltzmann factor and expanding it in a Taylor series, we obtained an exact representation of the partition function as an absolutely convergent series involving a family of $2\times2$ transfer matrices in an arbitrary uniform field. At zero field, the binomial decomposition of the spectral contributions permits an exact exponential resummation. The resulting finite sum over even domain-wall sectors provides a direct microscopic interpretation of the analytical solution and a reduction of the number of terms from exponential to linear in the chain length. The ordinary finite-size Ising partition function is recovered in the undeformed limit.

These results constitute the analytical foundation for a systematic investigation of the proposed model. Future work will address the extension and consolidation of finite-sum representations at nonzero field, thermodynamic observables, microscopic magnetization, spin correlations, and domain-wall energetics. Particular attention will be devoted to nonextensivity, thermodynamic scaling and the behavior of the model in the thermodynamic limit. The distinction between the microscopic magnetization and the observable conjugate to the field will also be important because the deformed Hamiltonian is generally nonlinear in $h$. Possible critical behavior requires a separate analysis and is not established by the present finite-size construction.

\section*{Acknowledgments}

Ignacio S. Gomez acknowledges support from the Department of Exact
and Natural Sciences of the State University of Southwest Bahia
(UESB), Itapetinga, Bahia, Brazil, and from PROFÍSICA (UESC),
Ilhéus, Bahia, Brazil. Ignacio S. Gomez also acknowledges financial
support from the Conselho Nacional de Desenvolvimento Científico
e Tecnológico (CNPq), Grant No. 316131/2023-7.

Ian de Jesus Fontenele Lopes acknowledges institutional support
from the Graduate Program in Physics (PROFÍSICA) of the State
University of Santa Cruz (UESC), Ilhéus, Bahia, Brazil, and
financial support from the Fundação de Amparo à Pesquisa do
Estado da Bahia (FAPESB).

\end{document}